\documentclass[sigconf, nonacm]{acmart}

\renewcommand\footnotetextcopyrightpermission[1]{}
\AtBeginDocument{%
  }

\usepackage{balance}
\usepackage{graphicx}               % For including graphics
\usepackage{colortbl}
\usepackage{xcolor}
\usepackage{booktabs}
\usepackage{array}
\usepackage{xspace}
\usepackage{changepage}

\newcommand{\GenAI}{GenAI\xspace}
\renewenvironment{quote}
  {\begin{list}{}%
     {\setlength{\leftmargin}{1em}%
      \setlength{\rightmargin}{1em}}%
   \item\relax
   \itshape}
  {\end{list}}

\definecolor{headerBg}{RGB}{45, 62, 80}       % dark slate
\definecolor{headerFg}{RGB}{255, 255, 255}    % white
\definecolor{sizeRowBg}{RGB}{213, 232, 212}   % soft green
\definecolor{groundsHdr}{RGB}{255, 255, 255}  % light grey
\definecolor{rowA}{RGB}{235, 242, 252}  
\definecolor{rowB}{RGB}{255, 255, 255}        % white

\begin{document}

\title{From ``not my code'' to ``this code is mine'': CS1 Student Ownership Dispositions Using Generative AI}


% \author{Author1}
% \email{author@email.com}
% \orcid{0000-0000-0000-0000}
% \affiliation{%
%   \institution{Author Institution}
%   \city{City}
%   \state{State}
%   \country{Country}
% }

% \author{Author2}
% \email{author@email.com}
% \orcid{0000-0000-0000-0000}
% \affiliation{%
%   \institution{Author Institution}
%   \city{City}
%   \state{State}
%   \country{Country}
% }

\author{Chris Bourke}
\email{chris.bourke@unl.edu}
\orcid{0000-0002-1626-054X}
\affiliation{%
  \institution{University of Nebraska--Lincoln}
  \city{Lincoln}
  \state{Nebraska}
  \country{USA}
}

\author{Justin Olmanson}
\email{jolmanson2@unl.edu}
\orcid{ORCID}
\affiliation{%
  \institution{University of Nebraska--Lincoln}
  \city{Lincoln}
  \state{Nebraska}
  \country{USA}
}

%\renewcommand{\shortauthors}{Bourke et al.}
\renewcommand{\shortauthors}{Bourke \& Olmanson}
%\renewcommand{\shortauthors}{Anonymous et al.}
%% No italics, no superscripts
%% Use footnote or author note to identify equal contribution and/or contact author info

\begin{abstract}
  % !TEX root = main.tex

The introduction of generative AI (\GenAI) is challenging notions of
\emph{ownership} in traditional software development.
A sense of ownership is foundational to project-based learning, student
engagement, and academic accountability, with implications for curriculum
development and educational policy. When an individual uses \GenAI to develop
software, they may do so in a variety of ways, yet how this affects their
sense of ownership over the resulting artifact and learning remains unclear.
While these issues have received attention in other contexts, including
creative writing, they remain relatively unexplored within computing.
We present a qualitative analysis of students' sense of ownership after using
\GenAI at the end of an introductory computing course. Using an inductive qualitative content analysis, whose results we interpret through existing and emerging ownership frameworks, we classify
dispositions of ownership claims and disclaims, identify the justifications
underpinning these dispositions, and characterize the learning processes
associated with students' use of \GenAI.
Our main finding is that disclaims of ownership are prevalent. However, a
substantial proportion of students claim ownership in whole or in part,
drawing on diverse justifications that illuminate how students negotiate
authorship, agency, and learning when programming with \GenAI.

%[TODO: if we have room, connecting this more explicitly to how it connects to learning... ]
\end{abstract}


% \ccsdesc[500]{Social and professional topics~CS1}



\maketitle

\section{Introduction}
\label{section:introduction}
% !TEX root = main.tex

The proliferation of Generative AI (\GenAI) has challenged traditional
notions of authorship and \emph{ownership}---the sense that ``this is mine''
because it is a product of some intellectual effort \cite{11344158,Hermann2025}.
We use the term ``ownership'' because it encompasses efforts that go beyond simply
writing code; in the context of \GenAI it includes guiding, prompting, prompt
refinement, troubleshooting, and debugging. Studies have found that users do
not treat \GenAI as a true author, but they also do not see themselves as
straightforward sole authors of \GenAI-assisted artifacts \cite{draxler_ai_2024}. 
Authorship and ownership are therefore being renegotiated around human
agency, varying levels of contribution, and overall control of what \GenAI
produces.

Understanding the human relationship with \GenAI is thus important. Krakowski
\cite{krakowski_human-ai_2025} argues that current ``efficiency''-based
perspectives on \GenAI are insufficient and that a fundamental reexamination
is required. This has far-reaching impacts for policymakers who seek to
recognize human--AI creation without erasing responsibility or agency. This
shift is already visible in industry, where professional developers often
spend more time reviewing and approving \GenAI code than writing it \cite{kam_what_2025}. 
For computing students, however, writing and solving problems themselves,
rather than relying on \GenAI, has been shown to be an integral part of
their matriculation and development \cite{prather_widening_2024,barcaui_chatgpt_2025,voeneky_intellectual_2022}.
At the same time, it is important to prepare students for the professional
landscape they will enter by introducing them to \GenAI-assisted approaches
to coding. This tension raises a question that has only begun to be
explored: how students view \GenAI code they did not write in terms of
ownership, their justification for this view, and how it impacts their
learning.

Understanding the human--\GenAI relationship with respect to sense of
ownership is important for several reasons. Without a sense of ownership,
accountability and responsibility become difficult to locate in a human
actor. Blaming \GenAI when things go wrong is pointless and counterproductive,
and there is little possibility of remediation. In industry, a sense of
ownership has been shown to be important for long-term productivity
\cite{Chen2026}. In the classroom, understanding how students specifically
view ownership can lead to more effective academic integrity policies and
clearer communication of those policies. A sense of ownership for students is
a sign that they are intellectually and meaningfully engaged with the
production of academic artifacts. Learners who feel a sense of ownership over
their work show improved motivation \cite{Shukla03082023}, engagement
\cite{Heino2026Fostering}, and achievement \cite{10.1111/hequ.70089}.

We contribute to this discourse by posing and addressing the following
research questions.

~

\begin{adjustwidth}{.25cm}{0cm}
\textbf{RQ1} How do introductory computing students view ownership with
respect to \GenAI code, and how do they justify these positions?
\end{adjustwidth}

\begin{adjustwidth}{.25cm}{0cm}
\textbf{RQ2} What learning dynamics do students experience when using
\GenAI?
\end{adjustwidth}

\section{Related Work}
\label{section:related_work}
% !TEX root = main.tex

% Philosophy in general

% TODO: cut this down severely 

% Modern concepts of authorship and intellectual ownership developed 
% through several distinct philosophical stages. Locke grounded ownership 
% in labor, arguing that individuals gain rights over property by investing 
% their effort in it, a principle later extended to intellectual creations. 
% Kant shifted the focus from labor to creative agency; his theory of artistic 
% genius helped lay the foundation for the Romantic conception of the author 
% as a uniquely creative individual whose works originate in imagination and 
% express a distinctive personality. Hegel further developed this view by 
% arguing that property serves as an expression of personality, making 
% intellectual works a means through which individuals externalize and realize 
% themselves in the world. Foucault, writing from a poststructuralist perspective, 
% challenged these assumptions, arguing that the author is not the natural origin 
% of meaning but a historical and social construct that organizes and regulates 
% discourse. Taken together, these thinkers illustrate a progression from viewing 
% ideas as the products of individual labor and creative genius to questioning 
% whether authorship itself can serve as a stable foundation for ownership, 
% authority, and meaning.

Modern concepts of authorship and intellectual ownership have evolved over
several centuries, from Locke's theory of labor, to Kant's
and Hegel's emphasis on creative agency and self-expression, and finally to
Foucault's critique of authorship as a social construct. These perspectives
illustrate changing conceptions of what it means to claim ownership of an
intellectual work.

Wegner's theory of Apparent Mental Causation \cite{wegner_illusion_2002} argues 
that the sense of ``I caused this action'' is a psychological interpretation 
rather than a direct observation of causation. He argues that conscious will is a 
``most compelling illusion'' that helps people track authorship, responsibility, 
and morality. He identifies three conditions for experiencing will: Priority, 
Consistency, and Exclusivity. When these are met, people attribute an action to 
themselves even if their thought did not truly cause it.

We interpret these conditions in the context of ownership and \GenAI. Priority 
(thought preceding action) is satisfied through planning, guiding, prompting, and 
prompt refinement. Users derive a sense of ownership from directing the \GenAI, 
even if it ultimately constructs the artifact. Consistency requires that thoughts 
match actions. When a generated artifact aligns with the user's intent, the sense 
of control and ownership is strengthened; hallucinations, misinterpretations, or 
erroneous outputs weaken it. However, effort required to correct generated code 
may strengthen ownership. Finally, Exclusivity requires the absence of another 
obvious cause. Because the \GenAI is itself an external causal agent, it most 
directly threatens the user's sense of ownership.

% Extended Creativity - Gaggioli et al.

% Gaggioli et al.\ \cite{gaggioli2025extended} propose the Extended 
% Creativity framework which identifies three modes by which \GenAI 
% can support and shape creative processes: Support (in which AI is
% used as a tool), Synergy (AI as a collaborator) and Symbiosis (where
% the distinction between human and \GenAI dissolve).  These levels
% identify a continuum of increasing autonomy and agency, but do so
% from the perspective of the \GenAI (though there is an implied 
% complementary offset of autonomy and agency with respect to the 
% human creator).

% Creative Ownership - Polimetla et al.

% Pierce et al.\ \cite{pierce_state_2003} developed Psychological Ownership Theory 
% a ``felt'' sense of ownership derived from investing time and effort into a work, 
% organization, relationship, etc.  They identify three major routes to this felt sense 
% of ownership of a ``target'' (object, idea, project, etc.).  An individual feels 
% a sense of ownership proportional to the level of \emph{control} they have over 
% the target.  The more they can use, influence or regulate a target the more it is
% experienced as part of the self.  Intimate knowledge of a target, close or
% detailed familiarity tie the target to the self.  Investment of the self involves
% putting time, energy, values and emotion into creating or caring for 
% something fuses the self and the target.

Pierce et al.\ \cite{pierce_state_2003} developed Psychological Ownership Theory, 
which describes a ``felt'' sense of ownership arising from investing time and effort 
in a work, organization, relationship, or other target. They identify three primary 
routes to psychological ownership. First, ownership increases with the degree of 
\emph{control} an individual has over a target (object, idea, project, etc.); the 
more one can use, influence, or regulate it, the more it is experienced as part of 
the self. Second, intimate knowledge of a target through close familiarity ties it 
to the self. Third, investment of the self---through time, effort, values, and 
emotion devoted to creating or caring for something---fuses the self and the target.

% Building on Pierce et al.'s work and other theories \cite{Rouse2013}, Polimetla et al.\ \cite{polimetla_paradigm_2026} developed a framework for \emph{creative} 
% ownership with three dimensions: Person (how an artifact relates to self), 
% Process (decisions, intentionality, effect by which it is created), and 
% System (material, collaborative, contextual conditions), with 3 
% subdimensions each.  Their framework is similar to much earlier work by 
% Rhodes \cite{Rhodes1961} (Person, Product, Process and Press) 
% which was extended by Gl\u{a}veneau \cite{Glaveanu2013} (Actor, Artifact, 
% Action, Audience and Affordances).  Their framework explicitly asks: 
% ``What does it mean for this to feel 'mine'?''.  The key findings were
% that those who identify a high-level of ownership to a creative artifact 
% tend to do so cohesively across all dimensions.  However, those who identify
% a low-level of ownership show a greater dispersion.  An individual may
% feel high-levels of ownership in one or more dimension but low-ownership
% levels in other dimensions that diminish the sense of ownership overall.
% For example an artist commissioned to produce a work of art may put a lot
% of time, effort and interpretive thought into the work but ultimately identifies
% with a low-level of ownership since the original idea does not reflect their
% own person vision.

Building on Pierce et al.'s work and other theories \cite{Rouse2013}, Polimetla et al.\ \cite{polimetla_paradigm_2026} developed a framework for \emph{creative} 
ownership with three dimensions: Person (how an artifact relates to self), 
Process (decisions, intentionality, effect by which it is created), and 
System (material, collaborative, contextual conditions), with 3 
subdimensions each.  Their framework is similar to earlier work by 
Rhodes \cite{Rhodes1961} and Gl\u{a}veneau \cite{Glaveanu2013}.  
Their framework explicitly asks: ``What does it mean for this to feel `mine'?''. 
The key findings were
that those who identify a high-level of ownership to a creative artifact 
tend to do so cohesively across all dimensions.  However, those who identify
a low-level of ownership show a greater dispersion.  An individual may
feel high-levels of ownership in one or more dimension but low-ownership
levels in other dimensions that diminish the sense of ownership overall.
For example, an artist commissioned to produce a work of art may put a lot
of time, effort and interpretive thought into the work but ultimately identifies
with a low-level of ownership since the original idea does not reflect their
own personal vision.

Our codes came from the data, not from these frameworks (Section 3.2). We used the frameworks of Wegner and Polimetla et al. after coding, to interpret the categories we found (Section 5).  

%%% For reference:
% Person:  
%   – Embodiment – How much do you feel that the finished product embodies your values, personality, and identity? 
%   – Occupancy – How often do you feel preoccupied with thinking about the product? 
%   – Recognition – Do you receive a lot of external recognition for your work?
% Process:  –
%   - Control – How much control did you have over the creative decisions that shaped the final product? 
%   – Intentionality – How intentional were you about the creative decisions that you made? 
%   – Effort – How much physical and/or mental effort did you put into this work?
% System:  
%   – Production – How closely did you physically work with the final product? 
%   – Abstraction – How closely did you conceptually work with the final product? 
%   – Interdependence – How independent were you during the creative process?

%%%% Transition
% studies that have has touched directly on aspects related to ownership/authorship in the context of GenAI

%% Ownership and AI
% TODO qual studies of professionals as well?

% Several qualitative studies have examined how students use and interact with \GenAI
% \cite{adeeb_how_2025}, how it has impacted learning \cite{hou_all_2025} and student
% and faculty perspectives \cite{rajabi_exploring_2023,zastudil_generative_2023}.  However,
% how \GenAI influences feelings of ownership in students with respect to code artifacts remains 
% relatively unexplored.  

% [TODO: better transition/structure here]

Research has examined perceptions of ownership and authorship with \GenAI among
students, faculty, and professionals in literary \cite{reza_co-writing_2025,tsao_beyond_2024},
professional \cite{lee_relying_2026}, and academic writing
\cite{sabbaghan_navigating_2025,akgun_author_2025, bozkurt_genai_2024, wu_ai_2026}.
These studies generally find that writers view neither the \GenAI nor themselves as
the sole author of AI-assisted work; instead, authorship is distributed between the
human and the \GenAI depending on how the system is used. Passive use (e.g.,
copying AI-generated content) can reduce ownership, meaningfulness, and
self-efficacy \cite{lee_relying_2026}, whereas greater user influence 
increases ownership.  Draxler et al.\ \cite{draxler_ai_2024} describe an
``AI Ghostwriter Effect,'' in which users do not view themselves as the sole
authors of AI-generated text but also avoid publicly attributing authorship to the
AI.  Lunn et al.\ \cite{lunn_doing_2026} found that a majority (64.1\%) of 
students felt that using \GenAI ``as though they were not truly doing the work themselves.''  
There is also neurological evidence \cite{kosmyna_your_2025} 
indicating that a sense of ownership diminishes as reliance on \GenAI increases.

In professional software development, Chen et al.\ \cite{Chen2026} identify
ownership as an important factor in long-term productivity. Developers value
ownership and accountability and worry that \GenAI may weaken collective code
ownership and erode junior engineers' debugging skills.

Seo et al.~\cite{10.1145/3742413.3789121} quantitatively studied psychological
ownership among advanced students and found that increasing \GenAI autonomy
``systematically reshaped developers' psychological relationships with code through
distinct patterns across ownership dimensions,'' reducing perceived ownership and
responsibility. However, they did not substantially examine how students justify
their ownership judgments. We address this gap in the present study.

\section{Methods}
\label{section:methods}

\subsection{Background}

New AI-related content was introduced into a CS1 course in fall 2025
at a large Midwestern US R1 institution.  Course policy allows students to use
a filtered AI agent \cite{10.1145/3631802.3631830,10.1145/3626253.3635427}.  
which adds a layer between the user and the AI to prevent 
it from directly providing solutions or while at the same 
time leveraging it for tutoring, explaining, and troubleshooting.  
% The filter may remove keywords or phrases or may add conditions such as 
% ``without providing actual code...` to prompts.  Likewise, if the AI does 
% provide substantial code snippets, the filter removes them from the 
% response.  Otherwise, no unfiltered AI was allowed on assignments or exams.
The course module under study consisted of a new lab and a substantial 
programming assignment that were assigned in the final two weeks of the 
semester.  The goal was to give students experience in using \GenAI 
while developing code, understanding its limitations, and proper usage.  

% original
% The lab introduced \GenAI to students by having them use it to debug a buggy 
% program that was supposed to determine if a given number was a Kaprekar 
% number of not.  The program was designed so that the \GenAI was not able to 
% solve it without substantial guidance (there are several definitions of 
% what a Kaprekar number is) to demonstrate its limitations.  The activity 
% then had students utilize the \GenAI to generate and extend a suite of 
% unit tests.

The lab introduced \GenAI to students by having them use it to debug a 
program and to generate and extend a suite of unit tests.  The programming 
assignment had students write a client that connected to a remote server 
to play a game of battleship. This involved utilizing several new 
concepts that were not covered in class including HTTP, using a 
RESTful API, and JSON data processing.  This activity was designed
to be slightly beyond a typical student's skill set but which would be completed
with the assistance of \GenAI.  It provided a visceral, interactive 
program that allowed students to visually test whether or not the program 
worked.

%\subsection{Data Collection}

Upon completion of the lab and programming assignment, students were asked 
to reflect on their experience and to provide free-form answers to several
questions, the two used for analysis in the present study were:

\begin{enumerate} 
 \item Do you feel that the code that was generated was ``your code''? Why or why not?
 \item What did you learn or conclude from using the LLM?
\end{enumerate}

% \begin{enumerate} 
%  \item What was your general experience using the LLM? Was it fun? Was it frustrating? What other words would you use to characterize your experience?
%  \item What did you notice or realize when using the LLM?  What do you think of the power of the LLM? What did you think of its limitations?
%  \item What did you learn or conclude from using the LLM?
%  \item Going forward, how will you use LLMs (if allowed) in future assignments? In your personal projects? In your future job?
%  \item Do you feel that the code that was generated was ``your code''? Why or why not?
% \end{enumerate}

This data was de-identified for research with approval from our 
Institutional Review Board.  After filtering for duplicates 
and incomplete answers, we had a sample size of $n = 68$.  Responses 
for each question varied from a single sentence to multiple paragraphs 
with an average of 63 words per response per question.

\subsection{Content Analysis \& Reliability}

We analyzed the responses via qualitative content analysis, in
which coding categories are derived from the data rather than from existing
theory~\cite{hsieh2005}. To develop the categories we used grounded-theory
techniques: open coding, constant comparison, and analytic
memos~\cite{corbinstrauss2015}.    Our aim was a set of categories and the relationships among them, not a new theory; this is within the scope of a content analysis~\cite{hsieh2005}. The analysis had four stages.

\emph{Open coding.} One author coded the responses to all five reflection
questions in ATLAS.ti in two passes, producing over 120 codes across 700+
quotations. We grouped the codes and arranged them by topic and frequency in code
maps~\cite{anfara2002}, which both authors reviewed in regular check-ins.

\emph{Codebook.} Both authors then consolidated the ownership and learning codes
into a fixed codebook with three parts: one mutually exclusive ownership
\emph{stance} per student (no, partial, or full ownership, or indeterminate when a
response took no position); multi-label \emph{grounds} for that stance; and up to
two \emph{learning} codes. The codebook came from the data. Seven of the eight
grounds are open codes from the first stage; for example, ``no code written''
became Production and ``limited understanding'' became Comprehension. The eighth,
Comprehension+, was added during consolidation for students who claimed code ownership
because they understood it. Each code has a definition, decision rules, and
example responses. Learning codes were assigned mainly from the second question,
drawing on other reflection answers when a student stated a learning conclusion
there.

\emph{Reliability.} Both authors independently applied the codebook to all 68
students' responses without seeing each other's codes. We computed Cohen's
$\kappa$~\cite{hsufield2003} only at this stage, after the codebook was fixed,
with the student as the unit: on the four-category stance, and on the presence or
absence of each ground and each learning code. We did not compute it during open
coding or codebook development because grounded theory
rarely calls for agreement statistics~\cite{mcdonald2019}. We computed it when the codebook was fully established. Our results report how many students took each stance and gave each
ground, and findings that rest on frequency counts need evidence that a second
coder applies the categories in the same way~\cite{mcdonald2019}. Stance agreement
was $\kappa = .79$ (63 of 68 students), ``substantial'' on the Landis and Koch
scale~\cite{8d20e0b8-89d8-3d65-bcf5-8c19d56ec4ab}. Agreement on individual
grounds ranged from $\kappa = .26$ to $.87$ (mean $.63$; 81--99\% raw agreement),
and on learning codes from $\kappa = .22$ to $.66$ (mean $.44$; 62--94\%). Some
low values belong to rare codes, where $\kappa$ stays low even when raw agreement
is high~\cite{feinstein1990}. The main substantive disagreements concerned the
threshold for Effort/Struggle and the boundary between the two AI-related learning
codes.

\emph{Consensus and interpretation.} We resolved each disagreement through
discussion, recorded the resulting rule in the codebook, and derived all counts in
Section~4 from the consensus coding. Only then did we compare the grounds with the
frameworks in Section~2 (see Section~5).

\section{Results}
\label{section:results}

Our analysis first identified each student's \emph{stance} on ownership: 
whether they considered what they produced with \GenAI to be theirs. We then coded 
the \emph{grounds} for these stances.  We identified 5 common grounds for the 
no ownership stance which we have labeled as Production, Comprehension, 
Effort/Struggle, Style/Signature, and Control.  We identified 3 additional 
grounds that were common among those that claimed ownership which we have 
labeled Guiding/Directing/Ideation, Intervention, and Comprehension+.  It 
was common for responses to indicate multiple grounds.  Students that 
claimed partial ownership had a combination of grounds.  Our findings 
are summarized in Table \ref{table:summary}.  To 
contextualize these dispositions within learning, we identified 4 common 
learning outcomes.  Students are referenced using randomly assigned (Sxx) 
identifiers, and $n$ denotes the number of students in each category.

\begin{table}
\caption{Ownership Stance \& Grounds Summary.  The total size and percentage 
are reported along with the number of students who used each identified 
ground(s) for their ownership claim or disclaim.}
\label{table:summary}
\centering
\renewcommand{\arraystretch}{1.25}
\begin{tabular}{>{\bfseries}lcccc}
\toprule
\rowcolor{headerBg}
\textcolor{headerFg}{\textbf{Ownership Claim}} &
\textcolor{headerFg}{\textbf{None}} &
\textcolor{headerFg}{\textbf{Partial}} &
\textcolor{headerFg}{\textbf{Full}} \\
\midrule
\rowcolor{sizeRowBg}
Size & 55 (83\%) & 4 (6\%) & 7 (11\%) \\
\midrule
\rowcolor{groundsHdr}
\multicolumn{4}{l}{\textbf{Grounds}} \\
\midrule
\rowcolor{rowA} Production        & 39 & 2 &   \\
\rowcolor{rowB} Comprehension     & 19 & 1 &   \\
\rowcolor{rowA} Effort/Struggle   & 10 &   &   \\
\rowcolor{rowB} Style/Signature   & 9  &   &   \\
\rowcolor{rowA} Control           & 1  &   &   \\
\midrule
\rowcolor{rowB} Guiding/Direction/Ideation & & 4 & 7 \\
\rowcolor{rowA} Intervention      &    & 2 & 4 \\
\rowcolor{rowB} Comprehension+    &    & 1 & 1 \\
\bottomrule
\end{tabular}
\end{table}

.

% \begin{figure}
%     \centering
%     \includegraphics[scale=0.75]{./figures/ownership_forces_model_1col}
%     \caption{Ownership Stance \& Grounds Summary.}
%     \Description{List of ownership stances and grounds.  For ``this code is mine''
%     ownership stance justifications include Student Project Orchestration, S}
%     \label{figure:summary}
% \end{figure}

\subsection{Ownership Stance}

We classified a total of 66 responses into three mutually exclusive categories: 
no ownership, partial ownership, and full ownership.  Two additional responses 
took no discernible ownership stance but did provide discernible data regarding 
learning dispositions.
%and so are excluded from stance/ground analysis but retained for learning outcome analysis.  

%% No ownership

The no ownership stance was the most common position and represented the overwhelming 
majority of responses with $n = 55$ (83\%).  These students fully credited 
the \GenAI.  Most often, the stances were a definitive ``no'' or more emphatic 
``it was not my code at all'' (S28) or used qualifiers such as "absolutely not'' (S09)
or ``definitely not'' (S10).  Other responses had more nuance or qualification
such as ``I do not think that the code is \emph{truly} mine'' (S03).  Others 
expressed no ownership in terms of a gut feeling, ``it doesn’t really \emph{feel} 
like my code'' (S35).

%% Partial ownership

Those that claimed partial ownership ($n = 4$, 6\%) credited specific contributions.  
Responses attempted to explicitly take a middle position, ``I'd say yes and no'' (S24)
or ``I feel that the final code was partly mine and partly generated by the LLM'' (S54).
% Interestingly, one response indicated that their position changed as they used the
% \GenAI over time, ``This was not my code in the beginning. But when I discovered the 
% potential for developing many types of battleship games, it became my code, or at 
% least, more so'' (S78).
%This is covered in the discussion section
%This parallels other research that made similar observations [TODO: cite, quote]

%% full ownership

Finally, there were $n = 7$ (11\%) responses we categorized as claiming full 
ownership for themselves with no or very little ownership credited to the \GenAI.  
Some were unequivocal, stating ``this code is mine'' (S15) while most others 
were nuanced in the same manner as no ownership stances, ``I have always felt that 
the output from AI is effectively your own'' (S13) or ``I believe the final code 
is my code'' (S18).

\subsection{Grounds: Non-Ownership}

\subsubsection{Production}

The prevailing grounds for declining ownership ($n = 39$) was that 
the actual production of code and artifacts was done by the \GenAI.  
Students expressed that since they did not write any (or very little 
of) the code, they had no ownership claim.

\begin{quote}
``No... I didn’t write any of it." (S35)
\end{quote}

Instead, the only contribution they felt was theirs was the direction 
given to the \GenAI,

\begin{quote}
``...it was not my code at all I told it what to do and it did it that's all.'' (S28)
\end{quote}

Students recognized that the role they play when using 
\GenAI is fundamentally different than the roles they've played when 
not using it.  

\begin{quote}
``There were very minor tweaks by me. I played more of a \textbf{creative director}." (S29)
\end{quote}

Another student felt that their role was relegated to a user instead of a creator/producer,

\begin{quote}
``It felt more like installing someone else's software and not making our own" (S46)
\end{quote}

% For these students, using the \GenAI was a fundamental departure from what they were
% used to.  When writing code directly, there was a clear ownership claim.

% \begin{quote}
% ``I believe that the code that I thought of first by myself is truly, my code." (S67)
% \end{quote}

\subsubsection{Comprehension}

The second most common grounds ($n = 19$) was that any ownership claim was excluded 
because the student had a limited understanding or comprehension of 
the code produced by the \GenAI.  

% \begin{quote}
% ``It was not my code. I have no idea how it works" (S02)
% \end{quote}

\begin{quote}
``I was able to understand what some of the stuff was doing, but I had no clue what a majority of it was actually doing." (S20)
\end{quote}

\begin{quote}
``No, i have no idea of any of the code that it made and lowkey have no idea how any of it works" (S33)
\end{quote}

Some took this a step further and felt that claiming ownership without understanding
was unethical.

\begin{quote}
``I believe there should be a big label on materials created using AI, because disguising an LLMs work as a person's work is ethically wrong" (S06)
\end{quote}

Without an authentic understanding of how the code works, some observed that it
would be impossible to troubleshoot, explain or extend it.

\begin{quote}
``[If] I was asked to troubleshoot it for a certain issue or to adjust it to do something else I would not be able to." (S47)
\end{quote}

\begin{quote}
``Truth be told if you pulled me to the side and asked me how the code actually worked 
and I couldn't use ChatGPT to explain it for me I couldn't reply with anything useful.  
I cannot look at the code I generated and say to myself `yeah I feel like \textbf{I} 
made this' because I would be lying. " (S71)
\end{quote}

\subsubsection{Effort/Struggle}

Some students ($n = 10$) felt that the lower amount of effort required 
to generate a complex coding project precluded ownership.  This suggests 
that one component of ownership is related to the amount of effort, work, 
or struggle needed to produce something.  

% \begin{quote}
% ``The amount of effort in problem solving that it takes to write your own code is on another level compared to what it takes to debug AI code. " (S55)
% \end{quote}

\begin{quote}
``I just put it into ChatGPT and just copy and pasted it. I did no real work except just putting the code into a file and running it. If I'm coding I want to actually think for myself and have a challenge but with this I just put a prompt in and got the code out of it without doing any thinking." (S38)
\end{quote}

\subsubsection{Style/Signature}

Other students observed that the \GenAI produced code had a style, structure or 
``feel'' that was completely different from what they would have produced, implying 
that there is a fundamental notion of a ``signature'' necessary for ownership.

\begin{quote}
``When you write your own code, there tends to be human aspects to it including organization 
and certain process that we prefer for clarity and reuse. While these things can be prompted 
within an AI, the code that an LLM writes is not going to be the same as what a human may write." (S45)
\end{quote}

Others observed that things as simple as variable naming or other stylistic elements
were not what they would have used.

\begin{quote}
``It is not the names I would have choose for variables and it formats things slightly 
differently. As well as it adds so many comments." (S12)
\end{quote}

This distinction was not limited to superficial code style, but extended to
program structure and approach.

\begin{quote}
``I feel like I would focus on the problem in a much different light.  It's almost 
hard to explain, but I feel like I would have done it in a much different way structurally, 
but similar in concept." (S77)
\end{quote}

\subsubsection{Control}

%TODO: should we remove or retain this, in the end we only coded it once and it was not
% very strong

Finally, one student felt a lack of ownership because they did not have much
agency over what the \GenAI produced, saying ``...it felt like I did not have much 
control over it'' (S43).  Although our coding scheme identified only one response 
in this category, this reflects a deliberately conservative threshold: we coded only 
responses that explicitly articulated the sentiment. Other students conveyed 
similar sentiments implicitly, but we excluded these to avoid confirmatory coding, 
interpreting ambiguous responses in ways that align with anticipated themes 
\cite{braun2006using}.

\subsection{Grounds: Ownership}
\label{subsection:ownershipGrounds}

\subsubsection{Guiding/Direction/Ideation}

Every student that claimed ownership justified it on the grounds that 
they had to guide and direct the \GenAI ($n = 7$).

\begin{quote}
``I made all the design and logic decisions — how the client should interact, 
how the algorithm should adapt, and how to handle wins/losses. ChatGPT simply 
wrote the implementation details I described" (S41)
\end{quote}

Ownership was also claimed because they were responsible for formulating
the ideas and prompts required to produce the code.

\begin{quote}
``I have always felt that the output from AI is effectively your own since it is based 
upon your own input so it is your own unique thought behind it." (S13)
\end{quote}

% Students recognized that the human is still the decision maker and attributed
% ownership due to this agency.

% \begin{quote}
% ``The LLM did not understand the assignment context on its own.  I had to decide 
% how the client should behave, choose how to structure the game loop, etc.  
% Without my input and understanding, the code would not function correctly.'' (S18)
% \end{quote}

Other responses were emphatic and unequivocal in their claim of ownership based
on their direction.

\begin{quote}
``This code is mine. I prompted, iterated, debugged, and validated it.  I directed 
every step based on feedback and testing. Ownership follows interaction and intent. 
The code emerges from my decisions, my prompts, my validation, and my understanding. 
\textbf{That makes it mine}.'' (S15)
\end{quote}

\subsubsection{Intervention}

Ownership was justified because human intervention 
was required to debug and troubleshoot \GenAI code.  This is
distinct from Guiding because human intervention was required based
on what the \GenAI produced and not part of the initial
planning or overall strategy.

\begin{quote}
``I made sure that it would take the right path 
strategically speaking. While the LLM did provide drafts, 
\textbf{I had to shape them into an actual working solution}. 
The final product which reflects my effort and 
understanding rather than the LLM's effort.'' (S05)
\end{quote}

Another student observed a certain level of expertise and
prior competence is required in order to be able to recognize
when a solution needs to be debugged.

\begin{quote}
``At the end of the day you can have someone who does not know 
how to code and use this and get code and it won't work properly 
because they don't have an understanding of it.  When I did it I 
went through trial and error but I got my code to work because 
I have been problem solving for a semester now.'' (S19)
\end{quote}

\subsubsection{Comprehension+}

Finally, one student justified ownership based on the confidence
that they \emph{would have} been able to produce a similar solution
without the \GenAI.

\begin{quote}
``In a way I knew I was able to come up with the code that was created. 
So I do feel it is my code because it is intaking my understanding. '' (S70)
\end{quote}

Though only one student had this code, it was a sentiment
that was shared with a student that claimed partial ownership.

\subsection{Grounds: Partial Ownership}
\label{subsection:partialClaimGrounds}

Students that claimed partial ownership did so using a combination
of grounds declining ownership (most commonly Production) as well
as grounds claiming ownership (most commonly Guiding).

% \begin{quote}
% ``I'd say yes and no. I provided the ideas for the code and the AI wrote it for me. Without me the AI wouldn't have been able to write the code.'' (S27)
% \end{quote}

\begin{quote}
``I feel that the final code was partly mine and partly generated by the LLM. I had to fix problems, connect different pieces, and understand how everything worked, so the final result felt like something I genuinely built with assistance.'' (S54)
\end{quote}

\subsection{Learning}

We also analyzed the common 
learning outcomes that students identified as a result of using 
\GenAI which were orthogonal to ownership dispositions 
with no discernible patterns between them. We identified 4 main 
themes, summarized in Table \ref{table:learning_outcomes}.  As 
with ownership dispositions, it was common for students to identify multiple learning 
outcomes.  
%7 students did not identify any discernible learning outcomes.

\begin{table}
\caption{Learning Outcomes Themes.}
\label{table:learning_outcomes}
\centering
\renewcommand{\arraystretch}{1.25}
\begin{tabular}{>{\bfseries}lc}
\toprule
\rowcolor{headerBg}
\textcolor{headerFg}{\textbf{Learning Outcome}} &
\textcolor{headerFg}{\textbf{Count}} \\
\midrule
\rowcolor{rowA} Domain/Technical    & 7 \\
\rowcolor{rowB} AI Literacy/Tooling & 41 \\
\rowcolor{rowA} AI Limitations      & 31 \\
\rowcolor{rowB} AI Learning Cost    & 15 \\
%\rowcolor{rowA} Minimal/NA          & 7 \\
\bottomrule
\end{tabular}
\end{table}

\subsubsection{Domain/Technical Knowledge} Several students ($n = 7$) 
identified learning new computing concepts related to the assignment 
and credited the \GenAI for acting as a tutor.

\begin{quote}
``The LLM actually taught me a lot about how to run the computer science terminal. It taught me a lot of the terminal input I needed to navigate it.'' (S17)
\end{quote}

% as well as specific concepts related to the assignment,

% \begin{quote}
% ``I did get to learn a little bit about how JSON interacted with HTTP requests'' (S71)
% \end{quote}

\subsubsection{AI Literacy/Tooling} Most commonly, students learned
how to navigate using \GenAI and best practices for leveraging 
it as a tool, specifically how to formulate a more effective prompt.

\begin{quote}
``...I wouldn't say I really `learned' how to do this task. Rather I learned how to make a prompt good enough for the AI to do it for me.'' (S23)
\end{quote}

% TODO: more quotes?

\subsubsection{AI Limitations} A common theme that students identified
was that \GenAI was prone to hallucinations, produced buggy code, or 
did not initially respond to prompts with full solutions, omitting 
essential details.  

\begin{quote}
``ChatGPT is a lobotomite that can only help you if the solution to your problem has already been solved and cannot provide any meaningful advice'' (S71)
\end{quote}

As a result, most claims of AI Literacy/Tooling learning outcomes were
often tempered with observations that \GenAI is not (yet) a replacement 
for humans.

\begin{quote}
``I do think it is a useful tool for programmers, but I don't think it is a replacement for human coders (yet...I need a job please don't replace me with a robot).'' (S77)
\end{quote}

% TODO: more quotes?

\subsubsection{AI Learning Cost} Less common, but still substantial,
students found that using \GenAI undermined the learning process and
cost them a learning opportunity.

\begin{quote}
``I feel like I would have gained much more from this if I had to figure out how to do all of this myself.'' (S75)
\end{quote}

Others observed that this can be mitigated if \GenAI is used more 
intentionally or responsibly.

% \begin{quote}
% ``I learned that LLM is a really good tool for learning, but can take away your learn just as well if used incorrectly.'' (S80)
% \end{quote}

% \begin{quote}
% ``...but having it do everything takes away the learning and just makes stuff harder than it should be.'' (S38)
% \end{quote}

\begin{quote}
``LLMs have the potential to be a great tool for learning, it just depends on what the user does / wants. I also realized that letting LLMs just generate the solution completely stops the learning part. I'm not thinking about what to do which hinders the learning process.'' (S26)
\end{quote}

Others found this missed opportunity affected them at an emotional level
leading to a feeling of disconnectedness. 

\begin{quote}
``It is just not fun to use, feels like \textbf{it takes the soul out of the work}.'' (S52)
\end{quote}

\section{Discussion}
\label{section:discussion}

% Outline

Our observations are both consistent with and extend established ownership frameworks.
In particular, each of the justifications can be seen as either strengthening or
weakening ownership with respect to Wegner's theory of Apparent Mental Causation
\cite{wegner_illusion_2002} and parallels one or more ownership dimensions identified 
by Polimetla et al.\ \cite{polimetla_paradigm_2026}, addressing \textbf{RQ1}.

% A. Priority
%   1. Claims strengthened
%     * Guiding/Direction/Ideation
%   2. Claims diminished
%     * Effort/Struggle
%     * Polimetla: Person/Occupancy; include quote on "didn't have to think about it at all"
%     * Polimetla: Process/Effort; 

Students that claimed ownership did so primarily on the basis that the initial 
ideation was their intellectual effort as was orchestrating \GenAI
which aligns with Wegner's Priority condition (that the thought occurs before the
action).  Similar results have been observed in creative writing.  Reza et al.\ 
\cite{reza_co-writing_2025} observed that ``content-focused writers (e.g., academics) 
prioritize ownership during planning, while form-focused writers (e.g., creatives) 
value control over translating and reviewing.''  In the context of using \GenAI to
produce code, these students emphasized the planning and direction of the \GenAI as 
contributing to their ownership rather than the final product.

Conversely, ownership claims were diminished for students who did not emphasize 
planning/guiding or for whom it was minimal as evidenced by the Effort/Struggle 
justification.  S46 exemplifies this when they observe ``We didn't even have to think 
about how to get it to work, it just did everything.''  Again, similar observations
have been made in creative contexts.  Zhou and Sterman argue that ``creative struggle'' 
is an essential aspect for supporting ownership over one's writing \cite{zhou2023creative}.
This also parallels Polimetla's Person/Occupancy (level of preoccupation with thinking
about the product) and Process/Effort (how much mental effort went into it) dimensions.
If a student engaged with the \GenAI in a passive manner, ``all I did was write prompts 
and ctrl-c ctrl-v.'' (S48) then the time and intellectual effort spent is minimized and
ownership is diminished.

% B. Consistency
%   1. Claims strengthened
%     * Intervention
%   2. Claims diminished (emph: different reasons)
%     * Comprehension
%     * Style/Consistency
%     * Polimetla: Person/Embodiment

Wegner's Consistency condition (the thought that makes the actions) is similar
with respect to students that claimed ownership and is strengthened further by
the Intervention justifications.  Students who had to troubleshoot, refine their
prompts, or debug \GenAI code had a stronger sense of ownership because additional
effort had to be made after-the-fact; it required additional thought to invoke
additional action either by the \GenAI or through manual debugging.  

Conversely, denied ownership with respect to Consistency is well explained by
the Comprehension and Style/Signature justifications.  Often, the \GenAI produced 
something that was not congruent with what the student thought it would produce
either because it was difficult to understand or did not match their own 
approach to computational problem solving.  This is consistent with Shihab et al. \cite{shihab_effects_2025} 
who observed that students reported concerns about not understanding how or why 
\GenAI solutions worked and is part of a broader concern of a risk of 
``intellectual debt'' \cite{voeneky_intellectual_2022} where the use of \GenAI 
as a ``cognitive crutch'' \cite{barcaui_chatgpt_2025} creates a situation where 
there is greater knowledge of \emph{what} works rather than \emph{why}.  Polimetla's
Person/Embodiment dimension (how much a product embodies a person's values, 
personality, identity) is relevant here as well.  The greater the disconnect
between the expected outcome in terms of comprehensibility and style, the
lower the sense of ownership a student has.

% C. Exclusivity
%   1. Claims strengthened
%     * Tool only claims
%     * Comprehension+
%   2. Claims weakened
%     * Production
%     * Control
%     * Polimetla: Process/Control

Finally, Wegner's Exclusivity (that there is no other obvious cause) 
is the most obvious condition by which ownership is weakened.  The Production 
justification among students who denied ownership is the most common and 
\emph{strongest} cause of ownership diminishment.  These factors, too,
are consistent with research in creative writing.  Lee et al.\ found that passive 
use of \GenAI content undermines self-efficacy and ownership while active 
collaboration with \GenAI preserved them \cite{lee_relying_2026}.  Similarly,
Draxler et al. \cite{draxler_ai_2024} found that the sense of ownership was higher
for those that had a higher level of influence on a text.  Polimetla's 
Process/Control dimension (how much control over the creative decisions) is
also in effect here and is exemplified by S43's explicit observations about
a lack of control.

For those that did claim ownership, the \GenAI as an ``obvious cause''
was dismissed or its role was minimized by those who viewed it as a mere 
``tool'' for producing something that they could have created (Comprehension+)
without it.  Similar statements were made by participants in a study by
Rajabi et al.\ \cite{rajabi_exploring_2023}; ``knowing the correct prompt 
for finding the right answers it to know the subject.''

In summary, our findings parallel other frameworks and research with respect 
to ownership.  Polimetla's final conclusion was that ownership is strongest
when feelings of ownership are high across \emph{all} dimensions but can 
easily diminish if ownership is low in even one or two dimensions.  We connect
this effect to the majority of students who denied ownership: there
were multiple justifications and each student often cited more than one for
denying ownership.  Likewise, for the few that claimed ownership, claims were
emphatic and spanned multiple dimensions and actions; ``I had to ... decide how the client 
should behave; choose how to structure the game loop; modify, debug, and 
integrate the generated code'' (S18). 

Ultimately, ownership is a spectrum.  The more actively a user engages with
\GenAI and treats it as a collaborator, the stronger the sense of ownership
\cite{draxler_ai_2024,lee_relying_2026,10.1145/3742413.3789121}.  As
S78 observed: ``This was not my code in the beginning. 
But when I discovered the potential for developing many types of battleship 
games, it became my code, or at least, more so.''

% original
% With respect to \textbf{RQ2}, the single most common learning outcome was a 
% meta-skill (AI Literacy/Tooling) while Domain/Technical CS understanding/knowledge 
% was the least prevalent.   In this particular set of \GenAI assignments,
% students mostly learned how to operate \GenAI as a tool while computing content
% learning was a latent benefit in a few cases.  With AI literacy becoming a 
% legitimate competency \cite{10.1145/3702652.3744217}, developing this meta-skill
% at an early stage may be recommended.  Our findings are analogous to other
% studies that show benefits, both positive and negative \cite{10.1145/3702652.3744217,10.1145/3772318.3790366,10.1111/bjet.13544}.
% The key takeaway for instructors is to introduce \GenAI so that self-regulation
% is preserved \cite{gandhi_thats_2025} or it risks true academic outcomes \cite{buswell_dont_2026}. 

With respect to \textbf{RQ2}, we observed no systematic relationship between 
learning outcomes and ownership stance: students who did not claim ownership 
were no more or less likely to report learning than those who claimed it. 
What students most often reported learning was a meta-skill, namely, how 
to operate \GenAI. Prompting, tool use, and recognizing AI's limitations 
exceeded learning CS content, which was at best a latent benefit.

In CS, AI literacy is an increasingly important competency \cite{10.1145/3702652.3744217}, 
Early, deliberate practice with it may prove to be valuable preparation 
for professional work in which developers increasingly review and direct 
generated code rather than write it. Yet several participants said that 
offloading production to \GenAI displaced the computational problem solving 
that produces understanding.  This aligns with findings that robust \GenAI 
assistance can supplant the effort required to program 
\cite{10.1145/3702652.3744217,10.1111/bjet.13544}. 
Many of our participants who did not claim ownership of the code 
because they recognized they could not troubleshoot or explain it 
demonstrated a level of metacognitive awareness that stands in 
contrast to the "illusion of competence" orientation often attributed 
to novices using \GenAI \cite{prather_widening_2024}. 
The implication for instructors is not to avoid \GenAI but to structure 
its use so that self-regulation and productive struggle are preserved 
in other parts of the curriculum or prepended to \GenAI code production 
episodes \cite{gandhi_thats_2025} to ensure that tool fluency is 
balanced with learning \cite{buswell_dont_2026}.

%TODO: tie self regulation back to the quotes from AI Learning Cost

% [Justin,students must constantly both self-regulate and use their AI literacy to ensure they are successful students and future engineers. ]

% ompentency With the current trends in 
% computing education, 

% given the way CS is going the meta-skill is a legitimate competency (we might cite: \cite{10.1145/3702652.3744217}
% (Review of what AI literacy is, "In synthesizing the 124 reviewed studies, three ways to conceptualize literacy—functional, critical, and indirectly beneficial—and three perspectives on AI—technical detail, tool, and sociocultural")

% also, an analog to our findings w a different population: \cite{10.1145/3772318.3790366}
% (Vibe coding observations with children/Scratch, "Findings show that vibe coding has both positive and negative impacts across three key contexts of children’s programming experience: acquisition, application, and creation. Across the stages of vibe coding—goal articulation, information interpretation, and outcome evaluation—children encounter distinct challenges.")

% and potentially: \cite{10.1111/bjet.13544}
% (Findings show that vibe coding has both positive and negative impacts across three key contexts of children’s programming experience: acquisition, application, and creation. Across the stages of vibe coding—goal articulation, information interpretation, and outcome evaluation—children encounter distinct challenges.)

\section{Limitations}
\label{section:limitations}

Our results are limited to a single cohort of students at a particular time and
may not be generalizable.  We also acknowledge that student answers may reflect
what they believe the instructor wanted to hear.  The prevailing view is that 
using unrestricted \GenAI in a course might be considered cheating and so responses 
may be more aligned with this than their true intent.

%new - proportion discussion
Though our results are consistent with other studies (the vast majority disclaimed
ownership), the proportion in our study was somewhat higher than others (e.g.\ 
Lunn et al.\ \cite{lunn_doing_2026}).  This may be due to the designed difficulty 
of the problem given to students which necessarily meant that reliance on \GenAI was 
higher.  Our results may reflect the difficulty of the task as much as general
student dispositions.

In addition, the proportion of ``partial ownership'' was nearly empty.  This may
be due somewhat to our conservative coding approach and preference for explicit
coding.  Some nuanced positions may have been absorbed into a more binary outcome
by the coding approach, or it may genuinely be binary in nature.  The wording of
the question may have also played a role in guiding students to one position or
the other, especially because it required them to justify the position.  
%end new

Dispositions may have also been specific to this particular set of assignments.
The project was not too complex overall, though it was designed to be more
complex than would typically be expected of a CS1 student.  As such, the
majority of students may have necessarily over relied on \GenAI to complete
the project and so perceptions of ownership would be diminished.

\balance
\section{Conclusion \& Future Work}
\label{section:conclusion}

Our study has contributed to the body of knowledge in understanding the
human-AI relationship with respect to a sense of ownership of \GenAI-assisted
artifacts.  While the overwhelming majority of novice computing students
do not view \GenAI code as their own, there is a significant population
of students who do.  Both populations use different justifications for their
stance, but both develop AI literacy and an understanding of its use as a tool
through exposure.

% TODO

% [J:
% unless we need to offer a conclusion, maybe we have an implications section instead: 

% which answers the question: when and why is the type of assignment studies herein merited and with what adjustments to maximize what we think of as strengths? ]


% \begin{acks}
% Acks
% \end{acks}

%\clearpage
%abbrvnat for initials only
\bibliographystyle{ACM-Reference-Format}
\balance
\bibliography{vibecoding_full}

%\appendix

\end{document}